%% file: main.tex
\documentclass[conference]{IEEEtran}
\IEEEoverridecommandlockouts

\usepackage{cite}
\usepackage{epstopdf}
\usepackage{amsmath,amssymb,amsfonts}
\usepackage{graphicx}
\usepackage{textcomp}
\usepackage{xcolor}
\usepackage{booktabs}
\usepackage{url}
\usepackage{hyperref}

\graphicspath{{figures/}}

\input{numbers}

\def\BibTeX{{\rm B\kern-.05em{\sc i\kern-.025em b}\kern-.08em
    T\kern-.1667em\lower.7ex\hbox{E}\kern-.125emX}}

\begin{document}

\title{Sensitivity of Expression-Derived Domains to\\
Analysis Choices in Three Visium Sections%
\thanks{Accepted at the 2026 IEEE International Conference on Big Data
(IEEE BigData 2026). Corresponding author: Sparsh Roy (sparshr@mit.edu).}%
\thanks{\copyright~2026 IEEE. Personal use of this material is permitted.
Permission from IEEE must be obtained for all other uses, in any current or
future media, including reprinting/republishing this material for advertising
or promotional purposes, creating new collective works, for resale or
redistribution to servers or lists, or reuse of any copyrighted component of
this work in other works.}}

\author{
\IEEEauthorblockN{
Sparsh Roy\IEEEauthorrefmark{1,2},
Kevin Zhou\IEEEauthorrefmark{2},
Adharv Pemmasani\IEEEauthorrefmark{2},
Arhaan Shah\IEEEauthorrefmark{3},
Samuel Girmachew\IEEEauthorrefmark{2}\\
William Langille\IEEEauthorrefmark{2},
Aarush Verma\IEEEauthorrefmark{4},
Ishant Ghimiray\IEEEauthorrefmark{5},
Fayzan Khan\IEEEauthorrefmark{6}}
\IEEEauthorblockA{
\IEEEauthorrefmark{1}Massachusetts Institute of Technology, sparshr@mit.edu\\
\IEEEauthorrefmark{2}Hopewell Valley Central High School\\
\IEEEauthorrefmark{3}Paradise Valley High School\\
\IEEEauthorrefmark{4}Windermere High School\\
\IEEEauthorrefmark{5}Columbus State Community College\\
\IEEEauthorrefmark{6}Summit High School}
}

\maketitle

\begin{abstract}
Spatial transcriptomics analyses involve many reasonable choices, from
normalization to clustering resolution, and a study usually reports one.
We ran a curated set of \Nspecs{} pipelines on three public Visium
sections (two mouse-brain, one breast-cancer) and all \FullNspecs{}
combinations of our listed options on two of them, and measured how much
the results agree. On the
mouse-brain H\&E section, the number of expression-derived domains ranged from
\ClustMin{} to \ClustMax{} across curated pipelines (mean pairwise ARI
\AriMean{}); in the factorial, mean pairwise ARI was \FullAriHne{} in brain
and \FullAriBreast{} in tumor. In a main-effects ANOVA on the factorial,
clustering resolution had the largest share of variance in domain count
(\FullHneRes{} in brain, \FullBreastRes{} in tumor), followed by the
neighbor-graph size. These are descriptive results for three sections;
our per-spot agreement score depends on a reference pipeline, our tests
ignore spatial dependence, and we report the consensus estimator and
single-pipeline predictor as exploratory. Code
and configuration are public.
\end{abstract}


\section{Introduction}
\label{sec:intro}

There is no universal formula for analyzing spatial transcriptomics data. Going from raw gene expression counts to a map of the tissue domains requires a multi-step pipeline that involves many choices at different steps: one must choose a method of normalization, decide how many highly variable genes (HVGs) to retain, and perhaps decide whether to use Leiden \cite{traag2019louvain} or Louvain \cite{blondel2008fast} clustering. Identifying spatially variable genes brings in more choices: this includes Moran's $I$, Spatial IDE, and nnSVG \cite{moran1950notes, svensson2018spatialde, weber2023nnsvg}. All options are defensible, yet a study usually only runs on one pipeline and reports that output. 

This is known as the garden of forking paths, a term coined by Gelman and Loken~\cite{gelman2013garden}. A reported result can actually depend on which path was taken, instead of the biology itself, even without deliberately cherry-picking the most statistically significant findings. However, multiverse analysis~\cite{steegen2016increasing} addresses
this by running many reasonable analyses and then reporting the spread of the outcomes. For example, a neuroimaging study demonstrated that when 70 teams analyzed the same neuroimaging dataset, they produced significantly different conclusions~\cite{botvinik2020variability}. So, while spatial transcriptomics benchmarks usually compare methods against a reference, we ask a different question: how much do reasonable analysis choices change the result on a fixed tissue section? 

We borrow the multiverse analysis idea into a spatial transcriptomics pipeline, running the analyses on three public Visium sections. We describe a configurable pipeline and a simple agreement score ($S^3$),
computed per spot, per gene, and for summary statistics
(\S\ref{sec:method}). We use it to measure how much the domains, SVG calls,
and a downstream classifier change across pipelines on two mouse-brain
sections and one breast-cancer section (\S\ref{sec:results},
\S\ref{sec:tumor}), and we run all 864 combinations of our options on two
of the sections (\S\ref{sec:factorial}). We also try two exploratory uses
of the pipeline collection: a co-association consensus and a
single-pipeline predictor of low-agreement spots (\S\ref{sec:consensus},
\S\ref{sec:downstream}).

\section{Related Work}
\label{sec:related}

Steegen~\emph{et al.}~\cite{steegen2016increasing} introduced multiverse
analysis and Simonsohn~\emph{et al.}~\cite{simonsohn2020specification}
specification curves, both in psychology. Gelman and
Loken~\cite{gelman2013garden} explained why analytic flexibility is a
problem even without deliberate $p$-hacking, and
Botvinik-Nezer~\emph{et al.}~\cite{botvinik2020variability} showed its
effect across 70 fMRI analysis teams. Spatial omics adds the problem that
cluster labels are arbitrary and must be matched before they can be
compared.

Standard analyses use SCANPY~\cite{wolf2018scanpy} and Squidpy~\cite{palla2022squidpy}, with
Louvain~\cite{blondel2008fast} or
Leiden~\cite{traag2019louvain,traag2011narrow} clustering and SVG detection
by Moran's $I$~\cite{moran1950notes},
SpatialDE~\cite{svensson2018spatialde}, or nnSVG~\cite{weber2023nnsvg}.
Reference atlases such as the DLPFC dataset~\cite{maynard2021transcriptome}
are used for benchmarking, and reviews~\cite{luecken2019current} compare
methods against such references. Multi-platform integration tools such as
MOSAIK~\cite{baptista2025mosaik} combine data sources but do not measure
analytical sensitivity.

Our co-association consensus (\S\ref{sec:consensus}) follows classical consensus
clustering~\cite{monti2003consensus} and cluster ensembles~\cite{strehl2002cluster}, which usually combine partitions from
one method under resampling or different random initializations. We
combine partitions from pipelines that differ in normalization, features,
graph, and clustering. We have not compared it against other ensemble
methods. 

Wu \emph{et al.}~\cite{wu2026instability} independently developed InSTability,
which measures per-spot disagreement across seven clustering methods
(BayesSpace, GraphST, Leiden, Louvain, SEDR, STAGATE, SpiceMix) on 18
benchmark samples, focusing on variation from repeated runs and choice of
method. We vary earlier preprocessing steps as well. However, we have not yet compared the two measures directly. 

\section{Method}
\label{sec:method}

\subsection{Pipeline space}
Each analysis stage is an axis (Table~\ref{tab:space}); the full Cartesian
product has 864 combinations. Most results use a curated set of \Nspecs{}
pipelines built around one canonical pipeline (log1p, 3000 Seurat HVGs, 30
PCs, $k=15$, Leiden at resolution 0.5): 12 change one setting from it, 10
change two, and 7 change three or more. The SVG test is fixed at Moran's
$I$. Because the curated set is not a factorial design and its axes are
correlated, it describes sensitivity around one pipeline rather than across
the whole space. Table~\ref{tab:curated} lists all \Nspecs{}. Section~\ref{sec:factorial}
reports the full factorial on two sections.
\begin{table*}[t]
  \centering
  \caption{The \Nspecs{} curated pipelines. Pipeline 1 is the canonical
  pipeline and the reference for label matching. Norm: transform after
  total-count scaling. HVG: Seurat (SE) or Cell Ranger (CR) flavor, $n$
  genes. Alg: Leiden (Le) or Louvain (Lo). Res: resolution. The set was
  chosen by hand to vary each axis around the canonical pipeline and to
  include a few multi-axis combinations; it is not a sample from the full
  space.}
  \label{tab:curated}
  \footnotesize
  \setlength{\tabcolsep}{3.5pt}
  \begin{tabular}{@{}rlllrrrlr@{\hspace{14pt}}rlllrrrlr@{}}
    \toprule
    \# & Norm & HVG & $n$ & PCs & $k$ & Alg & Res & \# & Norm & HVG & $n$ & PCs & $k$ & Alg & Res \\
    \midrule
    1 & log & SE & 3000 & 30 & 15 & Le & 0.5 & 16 & none & CR & 5000 & 30 & 15 & Le & 0.3 \\
    2 & log & SE & 2000 & 30 & 15 & Le & 0.5 & 17 & log & SE & 3000 & 50 & 15 & Le & 0.8 \\
    3 & log & SE & 5000 & 30 & 15 & Le & 0.5 & 18 & log & SE & 3000 & 50 & 15 & Lo & 0.5 \\
    4 & log & CR & 3000 & 30 & 15 & Le & 0.5 & 19 & log & SE & 3000 & 30 & 15 & Lo & 0.3 \\
    5 & sqrt & SE & 3000 & 30 & 15 & Le & 0.5 & 20 & log & SE & 3000 & 30 & 15 & Lo & 1.2 \\
    6 & none & SE & 3000 & 30 & 15 & Le & 0.5 & 21 & log & SE & 3000 & 30 & 6 & Le & 0.8 \\
    7 & log & SE & 3000 & 50 & 15 & Le & 0.5 & 22 & sqrt & SE & 3000 & 30 & 6 & Le & 0.3 \\
    8 & log & SE & 3000 & 30 & 6 & Le & 0.5 & 23 & sqrt & SE & 5000 & 30 & 10 & Le & 0.5 \\
    9 & log & SE & 3000 & 30 & 10 & Le & 0.5 & 24 & none & SE & 2000 & 30 & 15 & Le & 0.8 \\
    10 & log & SE & 3000 & 30 & 15 & Le & 0.3 & 25 & log & CR & 2000 & 30 & 15 & Le & 0.3 \\
    11 & log & SE & 3000 & 30 & 15 & Le & 0.8 & 26 & log & CR & 5000 & 50 & 10 & Le & 0.8 \\
    12 & log & SE & 3000 & 30 & 15 & Le & 1.2 & 27 & log & SE & 3000 & 50 & 6 & Le & 0.5 \\
    13 & log & SE & 3000 & 30 & 15 & Lo & 0.5 & 28 & sqrt & SE & 3000 & 30 & 15 & Lo & 0.8 \\
    14 & log & SE & 3000 & 30 & 15 & Lo & 0.8 & 29 & log & SE & 3000 & 30 & 10 & Le & 1.2 \\
    15 & sqrt & SE & 2000 & 50 & 6 & Lo & 1.2 & 30 & log & SE & 5000 & 30 & 15 & Lo & 0.5 \\
    \bottomrule
  \end{tabular}
\end{table*}

\begin{table}[t]
  \centering
  \caption{The analytical pipeline space.}
  \label{tab:space}
  \footnotesize
  \setlength{\tabcolsep}{4pt}
  \begin{tabular}{@{}p{0.30\columnwidth}p{0.63\columnwidth}@{}}
    \toprule
    Stage & Options \\
    \midrule
    Normalization & total-count to $10^4$, then $\log(1+x)$, $\sqrt{x}$, or no transform \\
    Feature selection & Seurat or Cell Ranger HVG flavor; \{2000, 3000, 5000\} genes \\
    Dimensionality & PCA, \{30, 50\} components \\
    Neighbor graph & $k$-NN in PCA space, $k \in \{6, 10, 15\}$ \\
    Clustering & Leiden / Louvain; resolution $\in \{0.3,0.5,0.8,1.2\}$ \\
    SVG test & Moran's $I$, BH-FDR $<0.05$ (fixed) \\
    \bottomrule
  \end{tabular}
\end{table}

\subsection{Pipeline details}
Each specification starts from the stored raw counts. Normalization scales
each spot to $10^4$ total counts (\texttt{sc.pp.normalize\_total}) and then
applies $\log(1+x)$, $\sqrt{x}$, or nothing. HVGs are selected with
\texttt{sc.pp.highly\_variable\_genes} using the \texttt{seurat} or
\texttt{cell\_ranger} flavor. The neighbor graph is SCANPY's default
\texttt{sc.pp.neighbors} on the PCA embedding (UMAP-style connectivities,
Euclidean distance); it is built in expression space, not physical space,
so clustering does not use spot locations. We call the resulting clusters
\emph{expression-derived domains} (``domains'' for short); spatial
information enters only through the boundary analysis and the SVG test.
We did not include spatially aware clustering methods. Leiden uses the
\texttt{leidenalg} backend and Louvain uses igraph's multilevel method,
both at the given resolution. Moran's $I$ uses
\texttt{sq.gr.spatial\_autocorr} on Squidpy's default Visium grid graph
(\texttt{sq.gr.spatial\_neighbors}) with 100 permutations and BH
correction over all HVGs tested in that specification. All random steps
use seed 42. Repeated runs of a fixed specification with the same
software versions gave identical spot labels; we have not checked
determinism across library versions. Package versions are pinned in the
repository (\texttt{constraints.txt}).

\subsection{Agreement score}
\label{sec:s3}
Let $\mathcal{S}$ be the set of specifications, $N=|\mathcal{S}|$, and
$c_s(i)\in\{1,\dots,K_s\}$ the cluster label of spot $i$ under $s$. Cluster
labels are arbitrary, so we match each specification to a reference
specification $s_0$ (the canonical pipeline) using the overlap matrix
$M^{(s)}_{ab}=|\{i: c_{s_0}(i)=a \wedge c_s(i)=b\}|$ and the one-to-one
assignment that maximizes total overlap (Hungarian
algorithm~\cite{kuhn1955hungarian}). If $s$ has more clusters than $s_0$,
the unmatched clusters all receive one shared overflow label, which is the
same in every specification. If $s$ has fewer clusters, some reference
labels go unused. With matched labels $\tilde c_s(i)$, per-spot agreement
is the fraction of specifications that give the most common label,
\begin{equation}
  S^3_{\text{spot}}(i) = \frac{1}{N}\max_{\ell}\left|\{s\in\mathcal{S}:\tilde
  c_s(i)=\ell\}\right| \in \left[\tfrac1N,1\right].
\end{equation}
Per-gene agreement is the fraction of specifications that call gene $g$ a
significant SVG,
\begin{equation}
  S^3_{\text{gene}}(g) = \frac1N\sum_{s\in\mathcal{S}} \mathbb{1}[g\in\text{SVG}_s].
  \label{eq:s3gene}
\end{equation}
For summary statistics such as the number of domains, we report the mean,
standard deviation, and range across $\mathcal{S}$. We also report mean
pairwise Adjusted Rand Index (ARI)~\cite{hubert1985comparing} between
specifications, which needs no label matching.

$S^3_{\text{spot}}$ has two main limitations. One-to-one matching handles
splits and merges poorly: when one pipeline splits a reference cluster in
two, only one half can match, and spots in the unmatched half count as
disagreeing. $S^3_{\text{spot}}$
also depends on the reference. Recomputing it with each of the
\RefRobustN{} mouse-brain specifications as the reference, the
section-wide mean changes little (standard deviation
\RefRobustAggMeanStd{} across references), but per-spot maps from different
references correlate at only \RefRobustMeanPearson{} on average (lowest
pair \RefRobustMinPearson{}), and a spot's score varies by
\RefRobustMeanPerSpotStd{} (standard deviation) across references. The
score is therefore not a reference-independent measure of spot stability.
We report it mainly as section-wide and regional summaries, and treat
per-spot uses (\S\ref{sec:consensus}, \S\ref{sec:downstream}) as
exploratory. A label-free local measure based on pairwise co-clustering
would avoid both problems and is left for future work.

\subsection{Statistical procedures}
\label{sec:stats}
We describe these procedures exactly because they have known weaknesses.
Permutation tests keep per-spot scores fixed and shuffle region or
boundary labels among spots ($B{=}1000$, preserving group sizes), with a
one-sided empirical $p$-value using add-one correction. The smallest
attainable value is $1/1001\approx0.001$; results at this floor are
reported as $p\le0.001$, meaning only that no permutation matched the
observed gap.
Depth-stratified tests shuffle labels only within
sequencing-depth deciles. Both tests treat spots as exchangeable and break
the spatial arrangement of the tissue, so they ignore spatial
autocorrelation and their $p$-values are likely too small. Region-level
bootstrap intervals resample specifications; the pathology
comparisons resample spots, which also ignores spatial dependence. We did
not correct for multiple comparisons. We therefore treat all tests as
exploratory and base conclusions on effect sizes, not $p$-values.
The variance decomposition fits an ordinary least-squares model of
domain count on all seven axes as categorical factors (main effects only,
no interactions):
\begin{align*}
  \text{domains} \sim{}& \text{norm} + \text{HVG method} + \text{HVG count}
  + \text{PCs}\\
  &+ k + \text{cluster method} + \text{resolution}.
\end{align*}
Each axis's share is its Type-II sum of squares divided by the sum of all
Type-II sums of squares plus the residual. Interactions and other unmodeled
structure fall into the residual, which we report. In the curated set the
axes are correlated, so the shares are not an exact partition. Intervals
are 95\% bootstrap intervals over 1000 resamples of pipelines.
Finally,
we correlate $S^3$ with sequencing depth (total UMI per spot).

In all three sections, a spot is a boundary
spot if any of its 6 nearest spatial neighbors has a different modal
matched label (the label behind its $S^3$); other spots are interior.
Because these labels come from the same pipelines whose agreement $S^3$
measures, the comparison is partly circular: it shows how much the
pipelines agree near transitions in their own ensemble labels, not that
biological boundaries are less stable. We did not compare against
reference-anatomy boundaries or vary the neighborhood size.

\subsection{Computational cost}
With $S$ spots, $H$ retained genes, $d$ PCA components, $P$ SVG
permutations, and $N$ specifications, each specification costs
$O(SHd + PSH)$, mostly from SVG permutation testing. Label matching adds
$O(NK^3)$, which is small since $K\ll S$. Specifications are independent
and are cached by a hash of their configuration.

\section{Data}
We use two 10x Genomics Visium mouse-brain coronal sections distributed with
Squidpy~\cite{palla2022squidpy}: an H\&E section (\Nspots{} spots, \Ngenes{}
genes) and a fluorescence-stained section (2{,}800 spots). Both are 10x
demonstration datasets with a 15-region anatomical annotation from Squidpy,
which we use as the reference. The public metadata do not state whether
the two sections come from the same animal, so we treat them as two
sections, not as independent biological replicates. We also use the public
10x Visium human breast-cancer section
\texttt{V1\_Breast\_Cancer\_Block\_A\_Section\_1} (invasive ductal
carcinoma; one patient; 3{,}798 spots). For this section, genes detected in
fewer than 10 spots are removed once, before any pipeline runs, so all
specifications use the same genes; the mouse-brain datasets are distributed
already filtered. For this section we use per-spot pathology annotations
(Invasive, Tumor, Surrounding tumor, Healthy) released with the SEDR
study~\cite{fu2021sedr}, matched to Visium barcodes. These labels were made
independently of every pipeline we evaluate. All data are public; we
generated none.

\section{Results: Mouse Brain}
\label{sec:results}

All results in this section are for the H\&E section with the curated
pipelines unless noted.

\begin{figure}[t]
  \centering
  \includegraphics[width=\linewidth]{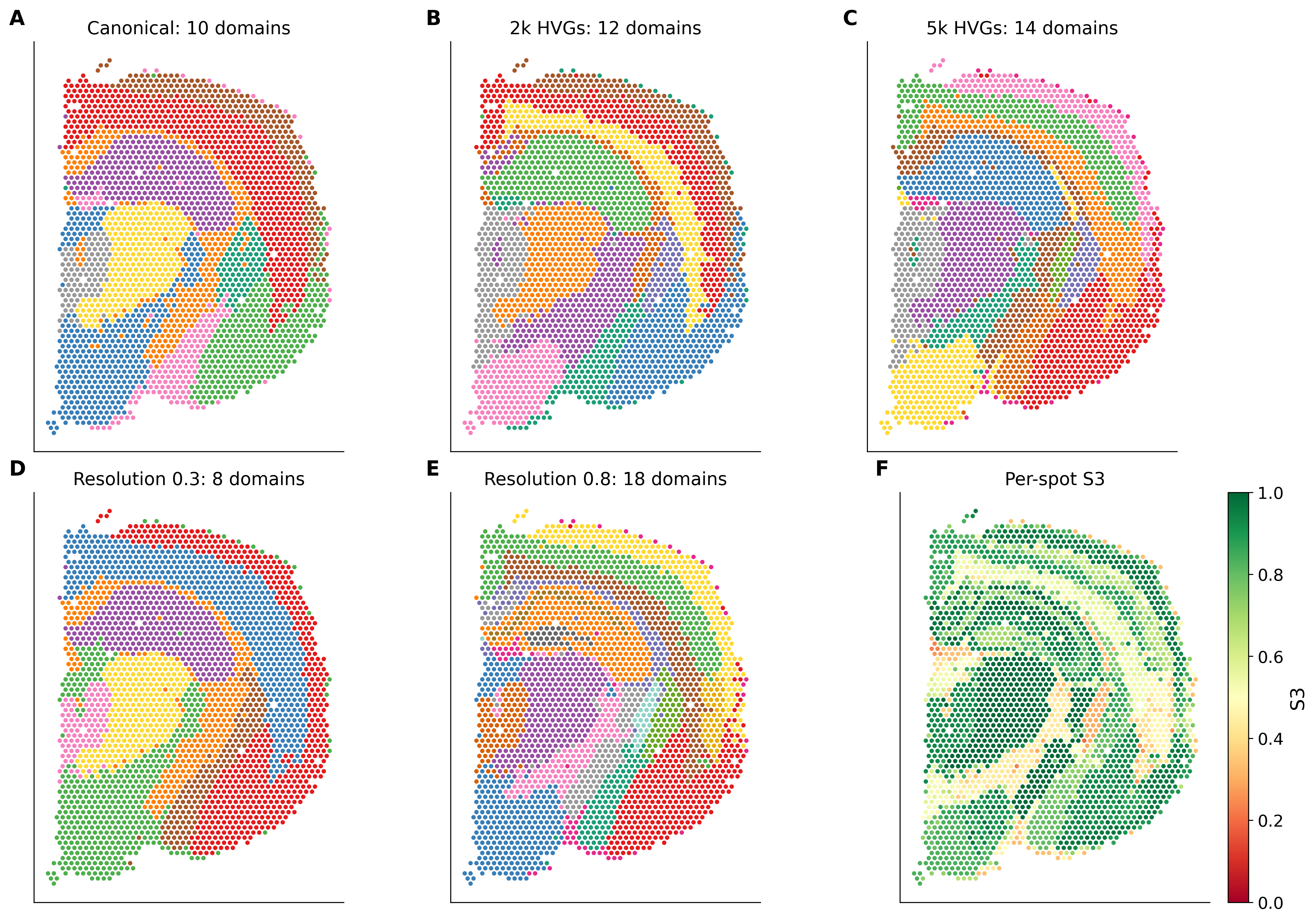}
  \caption{Mouse-brain H\&E section analyzed with five of the curated
  pipelines (A--E), which give 8--18 domains. (F) Per-spot $S^3$
  across all \Nspecs{} curated pipelines (reference: canonical pipeline).}
  \label{fig:montage}
\end{figure}

The number of domains ranges from
\ClustMin{} to \ClustMax{} across pipelines (mean
$\ClustMean{}\pm\ClustStd{}$; Fig.~\ref{fig:montage}). Mean pairwise ARI
between specifications is \AriMean{} (range $\AriMin{}$--$\AriMax{}$), so
the pipelines produce different partitions, not relabeled copies of one
partition.

\SpotStableFrac{} of spots
have $S^3\ge0.8$ and \SpotFragileFrac{} have $S^3<0.5$. Mean $S^3$ is
\BoundaryS{} for boundary spots and \InteriorS{} for interior spots (gap
\StakesGap{}; permutation $p\,\StakesP{}$, exploratory). Given how
boundaries are defined (\S\ref{sec:stats}) and the matching artifacts in
$S^3$ (\S\ref{sec:s3}), this gap partly reflects how the comparison is
built. We read it only as lower pipeline agreement near transitions in the
ensemble labels.

Individual
specifications agree with the reference anatomy at mean ARI \RefAriMean{}
(best \RefAriMax{}). \RegionsStable{} of \NregionsTotal{} anatomical regions
have higher mean $S^3$ than under label shuffling ($p<0.05$, uncorrected).
$S^3$ is nearly uncorrelated with sequencing depth ($r=\ConfoundR{}$).

In the curated set, resolution has the
largest share of variance in domain count (\CatHneRes{}, 95\% interval \CatHneResCI{}), then $k$
(\CatHneK{}, \CatHneKCI{}); the residual is \CatHneResid{}, and every
other axis is under 2\%. The wide intervals reflect only 30 correlated
pipelines; the factorial (\S\ref{sec:factorial}) gives a cleaner estimate.

Per-gene $S^3$ (Eq.~\ref{eq:s3gene}) is a
selection frequency, so a gene that is consistently \emph{not} called an
SVG scores near 0, the same as a gene that switches back and forth. By this
measure \GeneSelFreqLowFrac{} of genes have $S^3<0.5$, mostly genes that
are never called (\GeneRobustFrac{} are called in more than 80\% of
specifications). Call consistency, $\max(p_g,1-p_g)$ with $p_g$ the
selection frequency, separates the two cases: \GeneConsistentFrac{} of
genes are called consistently one way or the other, and the inconsistent
calls are concentrated in genes near the significance threshold.

\begin{figure}[t]
  \centering
  \includegraphics[width=0.9\linewidth]{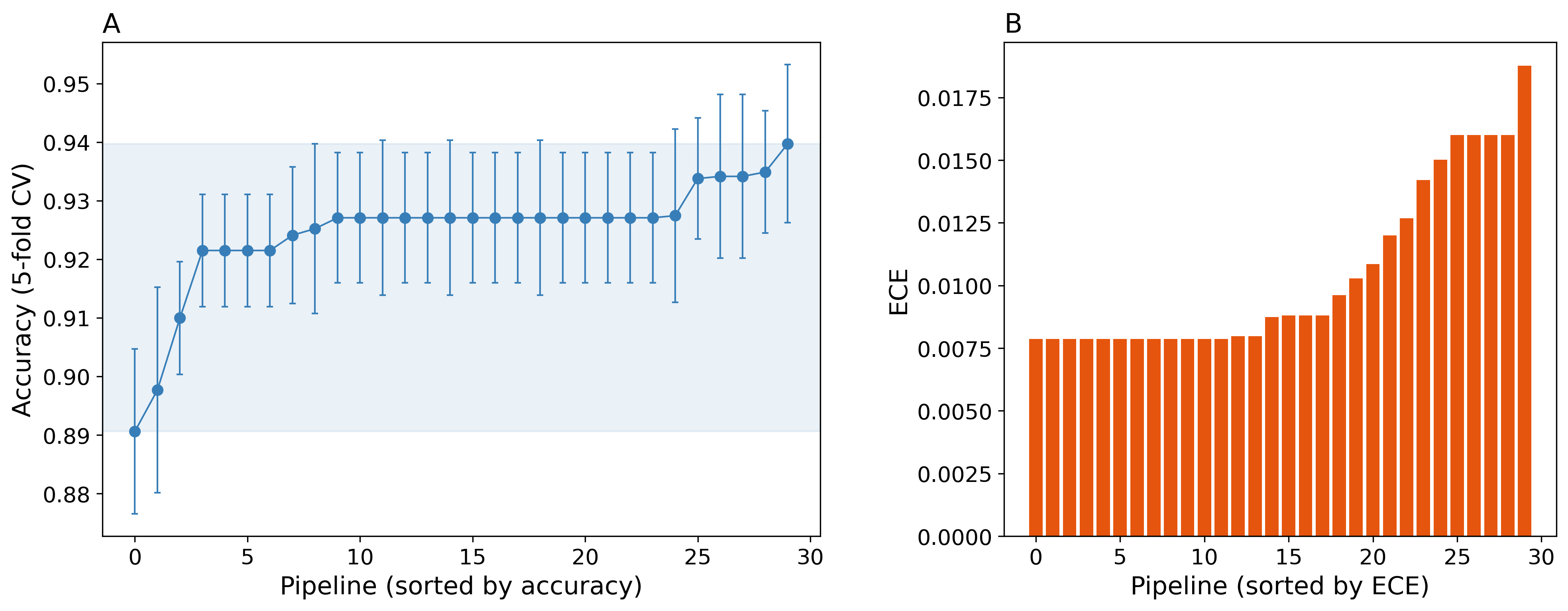}
  \caption{Accuracy (A) and expected calibration error (B) of a cross-validated
  anatomical-region classifier trained on each curated pipeline's embedding
  of the same mouse-brain section. Accuracy varies by \DownstreamRangePP{}
  percentage points across pipelines.}
  \label{fig:downstreamml}
\end{figure}

To test a downstream task, for each pipeline we trained a
logistic regression (scikit-learn defaults, no tuning) to predict the
reference anatomical region from that pipeline's standardized PCA
embedding, evaluated with stratified 5-fold cross-validation over randomly
assigned spots. Standardization was fit on all spots before splitting, and
folds are not spatially separated, so neighboring spots appear in both
training and test sets and absolute accuracies are likely optimistic. We
did not run a spatially blocked version or a non-expression baseline. With
that caveat, accuracy varies by \DownstreamRangePP{} percentage points
across pipelines ($\DownstreamAccMin{}$--$\DownstreamAccMax{}$) and the
multiclass Brier score varies more ($\BrierMin{}$--$\BrierMax{}$;
Fig.~\ref{fig:downstreamml}). The spread across pipelines, not the
absolute level, is the result of interest.

The fluorescence section shows a similar
$S^3$ distribution and similar pairwise ARI.

\begin{figure}[t]
  \centering
  \includegraphics[width=0.85\linewidth]{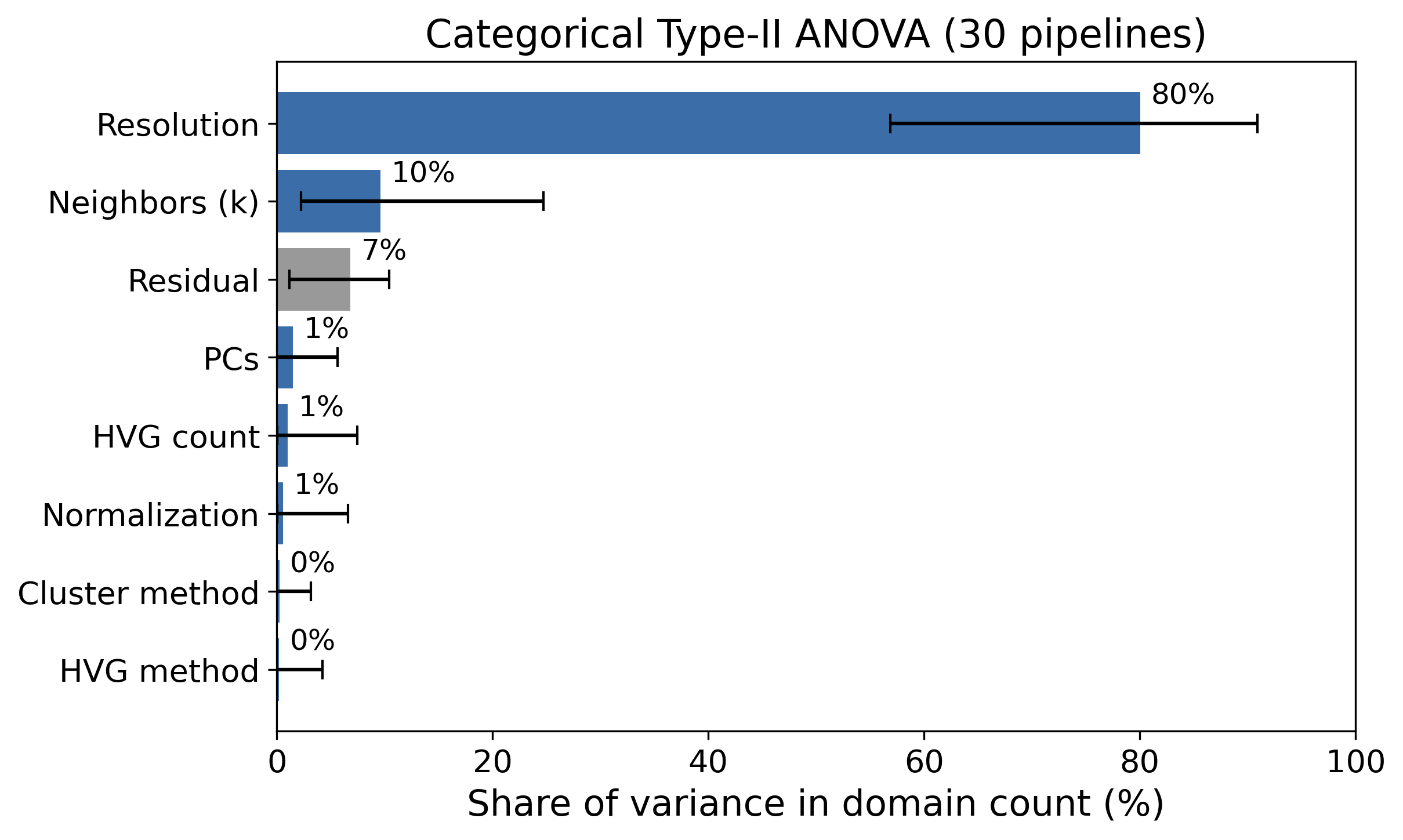}
  \caption{Type-II ANOVA shares of variance in domain count for the curated
  mouse-brain pipelines (main effects only; axes correlated, so shares are
  approximate; every axis categorical). Error bars are 95\% bootstrap
  intervals from resampling pipelines.}
  \label{fig:variance}
\end{figure}

\section{Results: Breast-Cancer Section}
\label{sec:tumor}

On the breast-cancer section with the curated pipelines, mean $S^3$ is
\TumorBoundaryS{} for boundary spots and \TumorInteriorS{} for interior
spots (gap \TumorGap{}; permutation $p\,\TumorStakesP{}$, exploratory;
same construction caveats as in brain). Unlike in brain,
$S^3$ is correlated with sequencing depth ($r=\TumorConfoundR{}$ versus
$\ConfoundR{}$), and boundary spots have lower depth. The gap remains under
the depth-stratified test ($p\,\TumorDepthP{}$), with the caveats of
\S\ref{sec:stats}.

\begin{figure}[t]
  \centering
  \includegraphics[width=0.9\linewidth]{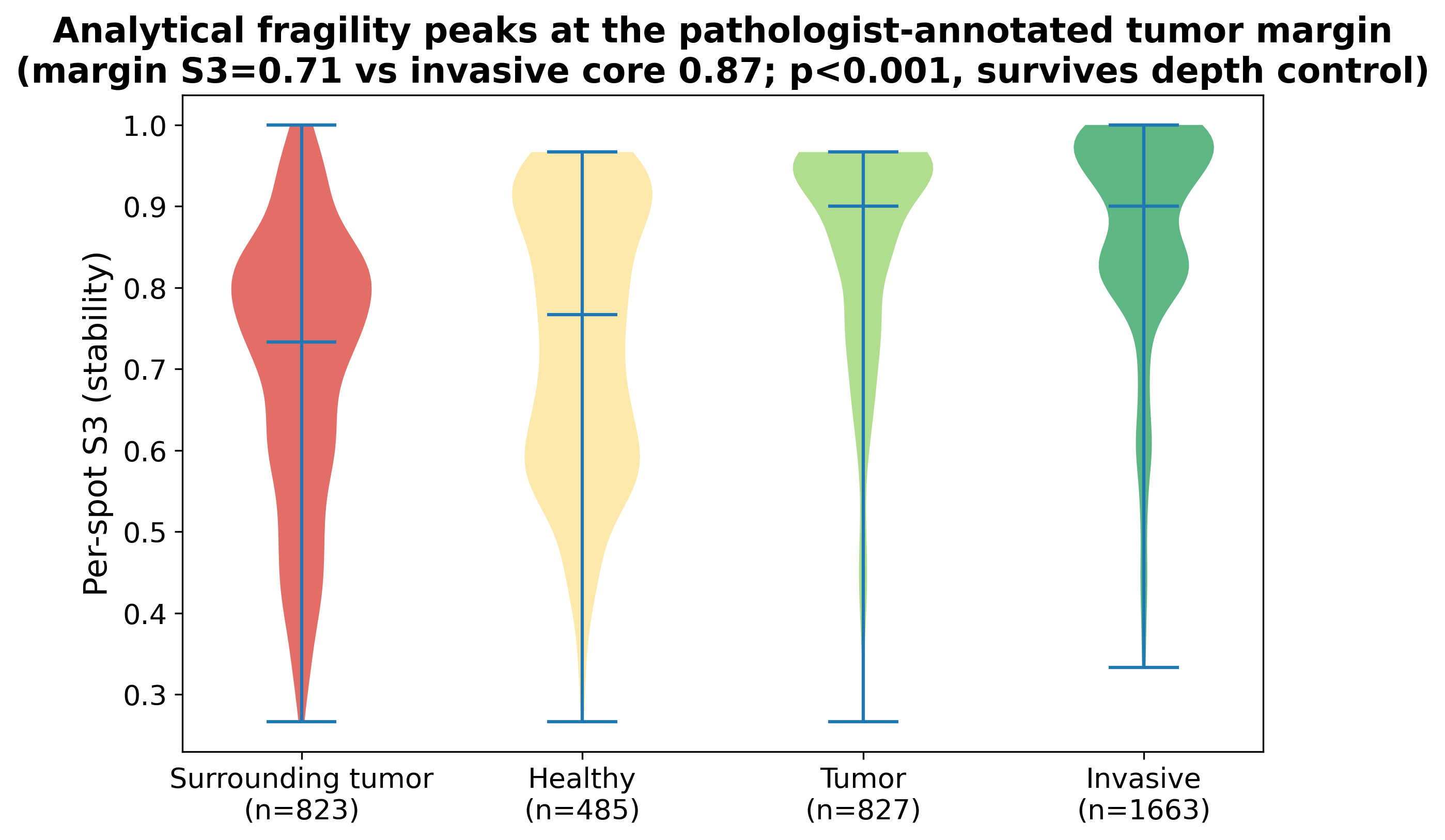}
  \caption{Per-spot $S^3$ by SEDR pathology region on the breast-cancer
  section (curated pipelines). Annotations were made independently of all
  pipelines in this study.}
  \label{fig:pathology}
\end{figure}

Using the SEDR annotations~\cite{fu2021sedr}
(Invasive, Tumor [in situ], Surrounding tumor, Healthy), mean $S^3$ is
\PathMarginS{} in the ``Surrounding tumor'' region, \PathInvasiveS{} in
the invasive region, and \PathHealthyS{} in healthy tissue (permutation
$p\,\PathP{}$; Fig.~\ref{fig:pathology}). The surrounding-tumor versus
invasive gap is \PathMarginInvasiveGap{} (95\% spot-bootstrap interval
$[\PathMarginInvasiveCILow{}, \PathMarginInvasiveCIHigh{}]$), and the
surrounding-tumor versus all-other-tissue gap is \PathMarginRestGap{}
($[\PathMarginRestCILow{}, \PathMarginRestCIHigh{}]$). These intervals
ignore spatial dependence and are likely too narrow. This is one section
from one patient, and ``Surrounding tumor'' is a dataset label, not a
verified surgical margin, so we make no general claim about tumor margins.

Resolution again has the largest share of variance in domain count
(\CatBreastRes{}, \CatBreastResCI{}), followed by $k$ (\CatBreastK{}) and
normalization (\CatBreastNorm{}, \CatBreastNormCI{}); residual
\CatBreastResid{}. We had expected the dominant axis to differ from
brain; in this section it did not.

\section{Full Factorial}
\label{sec:factorial}
We ran all \FullNspecs{} combinations of the options in
Table~\ref{tab:space} on the H\&E mouse-brain section and the
breast-cancer section. ``Full'' means only that these listed options are
exhausted: the factorial excludes spatially aware clustering, keeps the
SVG test fixed, and uses one random seed per pipeline, so it cannot
separate sensitivity to analysis choices from sensitivity to random
initialization. This design is balanced,
so the axes are uncorrelated and the Type-II shares approximately partition
the variance of the main-effects model; interactions remain in the
residual. Compared with the curated set, pipelines agree less (mean
pairwise ARI \FullAriHne{} vs.\ \AriMean{} in brain, \FullAriBreast{} in
tumor), and more spots have $S^3<0.5$ (\FullFragileHne{} in brain, \FullFragileBreast{} in tumor).

With all axes categorical, resolution has the largest share
(\FullHneRes{}, 95\% interval \FullHneResCI{} in brain;
\FullBreastRes{}, \FullBreastResCI{} in tumor), followed by $k$
(\FullHneK{}, \FullBreastK{}). In tumor, HVG method
(\FullBreastHvg{}, \FullBreastHvgCI{}) has a larger share than
normalization (\FullBreastNorm{}), and the residual is
\FullBreastResid{} (\FullBreastResidCI{}) versus \FullHneResid{} in
brain, which suggests larger interactions between choices in that section.
We did not fit interaction terms. Boundary spots have lower
$S^3$ than interior spots in both sections (gap \FullGapHne{} in brain,
\FullGapBreast{} in tumor; exploratory, with the construction caveats
above). We have not rerun the pathology, consensus,
or prediction analyses on the factorial.

\section{Exploratory: Consensus Across Pipelines}
\label{sec:consensus}

Both analyses in this and the next section rely on per-spot $S^3$, with
its reference dependence and shared overflow label (\S\ref{sec:s3}).

We build a co-association matrix (the fraction of curated specifications
that put each pair of spots in the same matched cluster) and cluster it
hierarchically to get consensus domains, on the mouse-brain H\&E section.
Single pipelines agree with the reference anatomy at ARI
\SingleWorstARI{}--\SingleBestARI{} (median \SingleMedianARI{}).

\begin{figure}[t]
  \centering
  \includegraphics[width=0.9\linewidth]{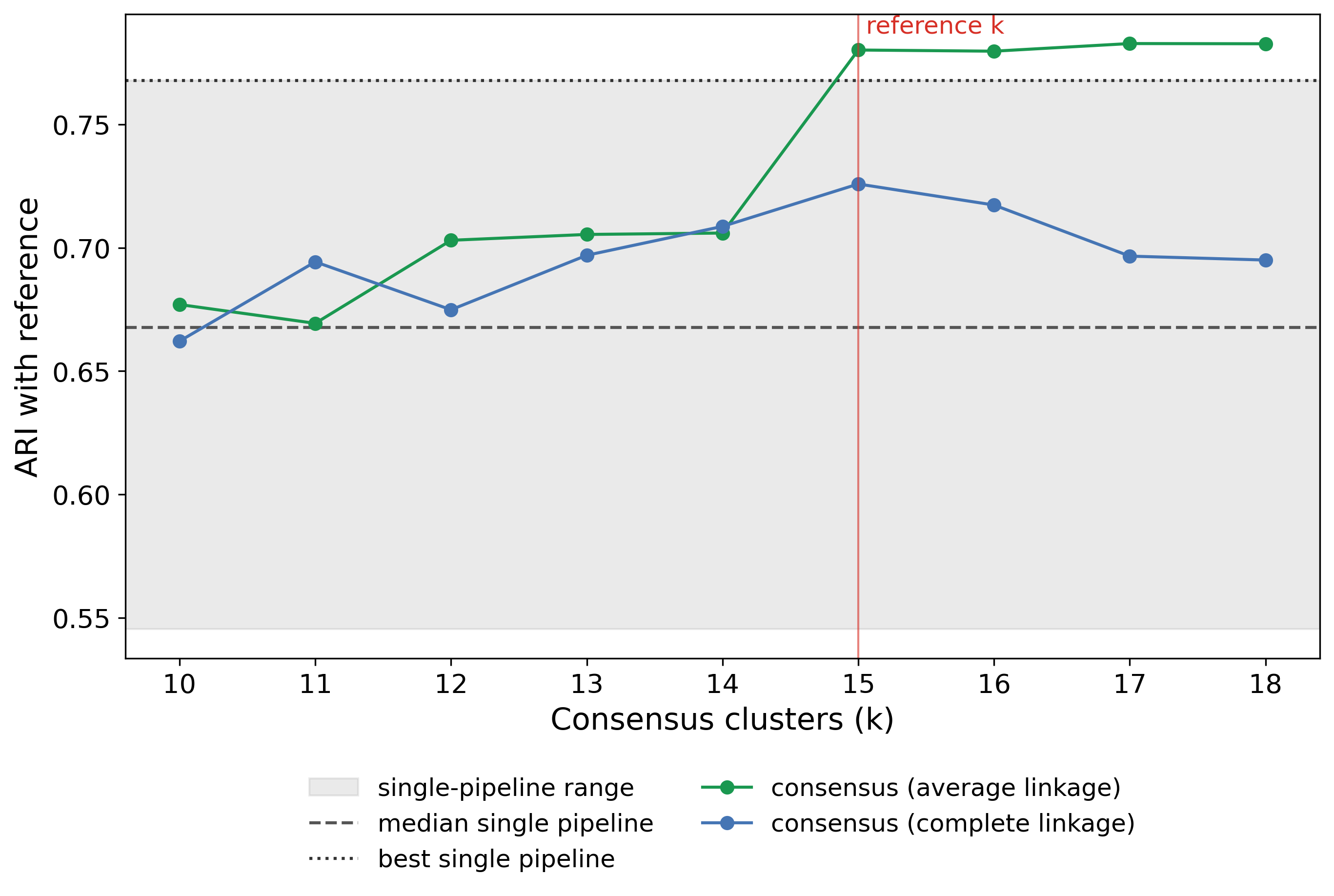}
  \caption{ARI with the reference anatomy for 18 consensus settings
  (reference-informed upper bound) against the distribution of single
  curated pipelines, mouse-brain H\&E section.}
  \label{fig:consensus}
\end{figure}

We evaluated 18 consensus settings (average or complete linkage, 10--18 clusters) against the reference. The best reaches ARI \ConsensusARI{}, similar to the best single pipeline, and \ConsensusBeatsMedianPct{} of the 18 settings exceed the median single pipeline (Fig.~\ref{fig:consensus}). These settings are closely related, so they are not independent comparisons, and choosing the best one uses the reference.

Without the reference, choosing the setting with the highest
mean silhouette width on the co-association distance picks \ConsensusBlindLinkage{} linkage with
$k=\ConsensusBlindK{}$ (ARI \ConsensusBlindARI{}); across the grid,
silhouette and reference ARI have Spearman $\rho=\ConsensusSilARISpearman{}$.
This rule was checked only on the same section used to evaluate it, and we
have not compared the consensus with other ensemble methods.

Where the consensus disagrees with the reference, $S^3$ is lower (mean
$0.69$ vs.\ $0.81$), and $S^3$ separates correct from incorrect consensus
spots at ROC AUC \ConsensusUncAUC{} (consensus accuracy \ConsensusAcc{}).
Given the reference dependence of per-spot $S^3$ (\S\ref{sec:s3}), this is
exploratory.

\section{Exploratory: Predicting Low-Agreement Spots}
\label{sec:downstream}

\begin{figure}[t]
  \centering
  \includegraphics[width=0.9\linewidth]{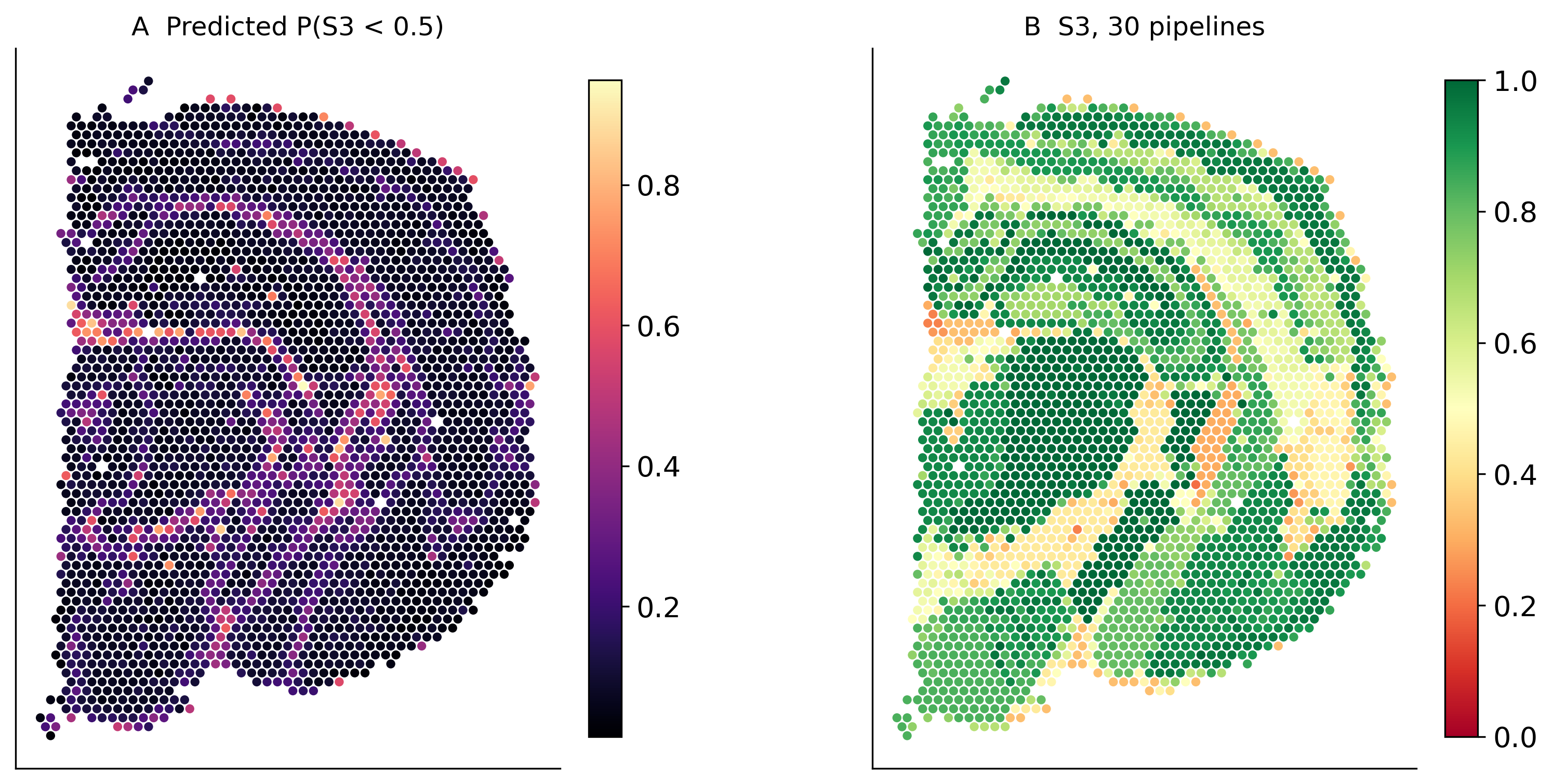}
  \caption{Left: predicted probability that a spot has $S^3<0.5$, from one
  pipeline's local features (random split). Right: $S^3$ across the curated
  pipelines. Mouse-brain H\&E section.}
  \label{fig:fragpred}
\end{figure}

We tested whether spots with $S^3<0.5$ in the curated set can be predicted
from features of one pipeline run on the mouse-brain H\&E section. The
target is this operational label, not biological unreliability. A logistic
regression uses four features from the canonical pipeline: local
transcriptomic heterogeneity (mean PCA distance to the 6 nearest spatial
neighbors), the fraction of those neighbors with a different cluster label,
total counts, and genes detected. With stratified 5-fold random
cross-validation, ROC AUC is \FragPredAUC{} (95\% bootstrap interval
$[\FragPredAUCRandomCILow{}, \FragPredAUCRandomCIHigh{}]$, label
permutation \FragPredPermP{}; Fig.~\ref{fig:fragpred}). Random splits put
neighboring spots in both training and test sets, so we also held out
\FragPredSpatialBlocks{} spatial blocks (k-means on coordinates) one at a
time (AUC \FragPredAUCSpatial{},
$[\FragPredAUCSpatialCILow{}, \FragPredAUCSpatialCIHigh{}]$) and then
removed training spots within \FragPredBufferMultiple{} median spot
spacings of the held-out block (\FragPredBufferDroppedPerFold{} spots per
fold on average; AUC \FragPredAUCBuffered{},
$[\FragPredAUCBufferedCILow{}, \FragPredAUCBufferedCIHigh{}]$). The best
single feature, neighbor disagreement, gives AUC $0.77$, and depth alone
gives $0.57$. All folds come from one section, so this does not show
transfer to new sections, specimens, or platforms.

\section{Practical Notes}
In each of the three sections we analyzed, resolution changed the number
of domains more than any other listed setting, followed by $k$, in the
curated set and (for two sections) the factorial. Studies using similar pipelines should at least report both
values, and ideally show results at more than one resolution. SVG calls
near the significance threshold changed most across pipelines, so a
per-gene selection frequency is a useful addition to an SVG list. Whether
these patterns hold in other tissues and platforms is untested.

\section{Limitations}
This is a descriptive study of three sections: two mouse-brain sections of
unknown biological independence and one breast-cancer section from one
patient. Its results describe these sections and do not establish
generalization across animals, patients, tissues, or platforms. The
per-spot score depends on the reference pipeline and handles split and
merged clusters poorly (\S\ref{sec:s3}). The permutation tests and
bootstraps ignore spatial dependence, and we made no correction for
multiple comparisons. The variance shares come from main-effects models that omit interactions; bootstrap intervals do not account for all sources
of uncertainty. The boundary proxy is derived from the pipelines and
was not varied in width. The SVG test was fixed, no spatially aware
clustering was included, and each pipeline used one random seed. The consensus and
predictor were evaluated on the same section they were developed on. Next
steps are a label-free per-spot agreement measure, spatially blocked
permutations and bootstraps, factorial models with interactions, and more
sections with independent annotations.

\section{Conclusion}
Across 30 curated and 864 factorial pipelines on three public Visium
sections, reasonable analysis choices changed the number and extent of
expression-derived domains substantially. In a main-effects model,
clustering resolution and $k$ accounted for most of the variation in
domain count in these sections. Pipelines agreed less near transitions in
their own ensemble labels, a comparison that is partly circular by
construction. These results argue for reporting key settings and, where
possible, results across several pipelines.

\section*{Reproducibility}
Code, configuration, pinned package versions, aggregate tables, statistical
outputs, and figure scripts are at
\url{https://github.com/ImSpxrsh/visium-pipeline-sensitivity}. The \FullNspecs{}-pipeline
sweeps ran on the MIT ORCD Engaging cluster under Slurm, with 4 CPUs and
16 GB of memory per task and a median of about two minutes per pipeline.
Analyses use NumPy~\cite{harris2020array}, SciPy~\cite{virtanen2020scipy},
scikit-learn~\cite{pedregosa2011scikit}, SCANPY~\cite{wolf2018scanpy}, and
Squidpy~\cite{palla2022squidpy}.

\section*{Acknowledgments}
The authors acknowledge the MIT Office of Research Computing and Data for
providing high performance computing resources that have contributed to the
research results reported within this paper.

\section*{Use of AI Tools}
An AI assistant (Claude, Anthropic) was used to edit the prose of this
manuscript. All analyses, 
results, and claims were done by the authors, who take full
responsibility for the content of this paper.

\bibliographystyle{IEEEtran}
\bibliography{references}

\end{document}

%% file: numbers.tex
\newcommand{\Nspecs}{30}
\newcommand{\Nspots}{2688}
\newcommand{\Ngenes}{18078}
\newcommand{\ClustMin}{8}
\newcommand{\ClustMax}{23}
\newcommand{\ClustMean}{13.8}
\newcommand{\ClustStd}{4.0}

\newcommand{\SpotStableFrac}{62\%}
\newcommand{\SpotFragileFrac}{14\%}
\newcommand{\GeneRobustFrac}{25\%}

\newcommand{\AriMean}{0.68}
\newcommand{\AriMin}{0.46}
\newcommand{\AriMax}{0.90}
\newcommand{\RefAriMean}{0.66}
\newcommand{\RefAriMax}{0.77}

\newcommand{\ConfoundR}{-0.13}
\newcommand{\RegionsStable}{6}
\newcommand{\NregionsTotal}{15}
\newcommand{\BoundaryS}{0.71}
\newcommand{\InteriorS}{0.83}
\newcommand{\StakesGap}{0.11}
\newcommand{\StakesP}{\le 0.001}
\newcommand{\DownstreamRangePP}{4.9}
\newcommand{\DownstreamAccMin}{0.89}
\newcommand{\DownstreamAccMax}{0.94}
\newcommand{\BrierMin}{0.089}
\newcommand{\BrierMax}{0.159}
\newcommand{\ConsensusARI}{0.78}
\newcommand{\SingleMedianARI}{0.67}
\newcommand{\SingleBestARI}{0.77}
\newcommand{\SingleWorstARI}{0.55}
\newcommand{\ConsensusBeatsMedianPct}{94\%}
\newcommand{\ConsensusUncAUC}{0.69}
\newcommand{\ConsensusAcc}{86\%}
\newcommand{\FragPredAUC}{0.75}
\newcommand{\TumorBoundaryS}{0.73}
\newcommand{\TumorInteriorS}{0.87}
\newcommand{\TumorGap}{0.15}
\newcommand{\TumorStakesP}{\le 0.001}
\newcommand{\TumorConfoundR}{0.45}

\newcommand{\TumorDepthP}{\le 0.001}
\newcommand{\PathMarginS}{0.71}
\newcommand{\PathInvasiveS}{0.87}
\newcommand{\PathHealthyS}{0.74}
\newcommand{\PathP}{\le 0.001}

\newcommand{\PathMarginInvasiveGap}{0.16}
\newcommand{\PathMarginInvasiveCILow}{0.148}
\newcommand{\PathMarginInvasiveCIHigh}{0.173}
\newcommand{\PathMarginRestGap}{0.13}
\newcommand{\PathMarginRestCILow}{0.122}
\newcommand{\PathMarginRestCIHigh}{0.146}
\newcommand{\GeneSelFreqLowFrac}{71\%}
\newcommand{\GeneConsistentFrac}{89\%}
\newcommand{\FragPredAUCRandomCILow}{0.722}
\newcommand{\FragPredAUCRandomCIHigh}{0.777}
\newcommand{\FragPredPermP}{$p\le0.001$}

\newcommand{\FragPredAUCSpatial}{0.70}
\newcommand{\FragPredAUCSpatialCILow}{0.665}
\newcommand{\FragPredAUCSpatialCIHigh}{0.732}
\newcommand{\FragPredSpatialBlocks}{10}
\newcommand{\FragPredAUCBuffered}{0.68}
\newcommand{\FragPredAUCBufferedCILow}{0.647}
\newcommand{\FragPredAUCBufferedCIHigh}{0.718}
\newcommand{\FragPredBufferMultiple}{3}
\newcommand{\FragPredBufferDroppedPerFold}{132}
\newcommand{\RefRobustN}{30}
\newcommand{\RefRobustMeanPearson}{0.71}
\newcommand{\RefRobustMinPearson}{0.25}
\newcommand{\RefRobustMeanPerSpotStd}{0.097}
\newcommand{\RefRobustAggMeanStd}{0.026}
\newcommand{\ConsensusBlindLinkage}{average}
\newcommand{\ConsensusBlindK}{15}
\newcommand{\ConsensusBlindARI}{0.780}

\newcommand{\ConsensusSilARISpearman}{0.72}

\newcommand{\CatHneRes}{80\%}
\newcommand{\CatHneResCI}{57--91\%}
\newcommand{\CatHneK}{10\%}
\newcommand{\CatHneKCI}{2--25\%}

\newcommand{\CatHneResid}{7\%}

\newcommand{\CatBreastRes}{73\%}
\newcommand{\CatBreastResCI}{47--87\%}
\newcommand{\CatBreastK}{10\%}

\newcommand{\CatBreastNorm}{6\%}
\newcommand{\CatBreastNormCI}{0--21\%}

\newcommand{\CatBreastResid}{10\%}

\newcommand{\FullHneRes}{81\%}
\newcommand{\FullHneResCI}{79--82\%}
\newcommand{\FullHneK}{10\%}

\newcommand{\FullHneResid}{6\%}

\newcommand{\FullBreastRes}{63\%}
\newcommand{\FullBreastResCI}{60--66\%}
\newcommand{\FullBreastK}{8\%}

\newcommand{\FullBreastNorm}{1\%}

\newcommand{\FullBreastHvg}{6\%}
\newcommand{\FullBreastHvgCI}{5--8\%}
\newcommand{\FullBreastResid}{20\%}
\newcommand{\FullBreastResidCI}{19--22\%}
\newcommand{\FullNspecs}{864}
\newcommand{\FullAriHne}{0.63}
\newcommand{\FullFragileHne}{19\%}
\newcommand{\FullGapHne}{0.11}
\newcommand{\FullAriBreast}{0.51}
\newcommand{\FullFragileBreast}{17\%}
\newcommand{\FullGapBreast}{0.22}